\documentclass[aps,prl,preprint,titlepage,groupedaddress,nobibnotes,amsmath,amssymb,floatfix]{revtex4-2}
\usepackage{graphicx}
\usepackage{xcolor}
\definecolor{linkblue}{RGB}{22,73,123}
\usepackage[colorlinks=true,linkcolor=linkblue,citecolor=linkblue,urlcolor=linkblue]{hyperref}
\hypersetup{pdfauthor={Yifei Liu and Heping Xie},pdfdisplaydoctitle=true}
\newcommand{\institute}{State Key Laboratory of Intelligent Construction and Healthy Operation and Maintenance of Deep Underground Engineering, Shenzhen University, Shenzhen 518060, China}
\newcommand{\FC}{\mathcal{F}_{\mathrm C}}
\newcommand{\veff}{V_{\mathrm{eff}}}
\newcommand{\kopt}{k_{\mathrm{opt}}}
\newcommand{\degree}{^{\circ}}
\newcommand{\au}{\ensuremath{{}^{\circ}\!\cdot\!\%}}

\newcommand{\nvec}{\mathbf{n}}
\newcommand{\rvec}{\mathbf{r}}
\newcommand{\uvec}{\mathbf{u}}
\newcommand{\evec}{\mathbf{e}}
\newcommand{\trans}{\mathrm{T}}
\newcommand{\kB}{k_{\mathrm B}}
\newcommand{\paperdate}{December 13, 2026}
\ifdefined\XeTeXversion
  \DeclareFontFamily{OT1}{clbold}{}
  \DeclareFontShape{OT1}{clbold}{bx}{n}{<->cmbx10}{}
  \DeclareMathAlphabet{\mathbf}{OT1}{clbold}{bx}{n}
\fi
\hypersetup{pdftitle={Casimir-Lagrange Trapping}}
\newcounter{topic}
\newcommand{\lead}[1]{\stepcounter{topic}\pdfbookmark[1]{#1}{topic.\thetopic}\emph{#1.}---}
\newcommand{\paperref}[2]{\bibitem{r#1}#2}

\begin{document}

\title{Casimir--Lagrange Trapping}
\author{Yifei Liu}
\email[]{yfliu@szu.edu.cn}
\author{Heping Xie}
\email[Corresponding author, ]{xiehp@szu.edu.cn}
\affiliation{\institute}
\date{\paperdate}

\begin{abstract}
Casimir forces between ordinary dielectrics cannot sustain stable static levitation in vacuum.
We show that rotating sources can trap a nanoparticle near a saddle of the Casimir free energy by the same Coriolis mechanism that stabilizes motion near the Lagrange point $L_4$.
Tilting the rotation axis couples all three modes and raises the limiting ratio of destabilizing to restoring curvature from 3 to 10.14, above the nonretarded and retarded dipolar values of 7 and 8.
For stationary points with nonpositive Hessian trace, we derive a necessary and sufficient criterion for three-dimensional linear stabilization by rotation using only the static curvatures.
Two curvature ratios guide our inverse design.
Reshaping the sources alone expands the stability window area by nearly two orders of magnitude.
We propose testing Casimir--Lagrange trapping in a levitated optomechanics experiment by measuring nanosphere survival and axial displacement spectra as two gold-coated needles rotate.
\end{abstract}
\maketitle

Casimir forces between neutral bodies arise from electromagnetic vacuum fluctuations. At small separations they can cause micro- and nanoscale components to stick together~\cite{r1}.
Using these forces for levitation could eliminate contact friction in precision force measurements and nanoscale manipulation~\cite{r2,r3}.

Most schemes for Casimir levitation balance attraction with repulsion.
In a liquid, the dielectric contrast between the bodies and the medium can produce short-range repulsion and long-range attraction~\cite{r2,r3}.
An applied magnetic field can reverse the force in a ferrofluid~\cite{r4}, and temperature controls the repulsive critical Casimir force in a near-critical mixture~\cite{r5}.

For ordinary nonmagnetic materials in vacuum, Rahi, Kardar, and Emig~\cite{r6} extended Earnshaw's theorem to Casimir interactions.
The principal curvatures of the Casimir free energy sum to a nonpositive value.
Even where the net force vanishes, the Casimir force cannot provide a linear restoring force in all three directions.

Can Casimir attraction alone trap a neutral nanoparticle dynamically?
Near the triangular Lagrange point $L_4$, the Coriolis force stabilizes motion in the orbital plane, while gravity restores out-of-plane displacements~\cite{r7,r8}.
Experiments have used this mechanism to guide light beams~\cite{r9}, and a similar scheme has been proposed for electron beams~\cite{r10}.

Dipolar dispersion potentials are much steeper than the Newtonian potential~\cite{r11}.
The instability along one direction can overwhelm the restoring force along either of the other two.
We show that tilting the rotation axis allows both restoring directions to counter the instability together.
We derive a curvature criterion for three-dimensional Casimir--Lagrange (CL) trapping, use it to design sources that widen the stability window, and propose a test with rotating gold-coated needles.

\begin{figure}[!tbp]
\centering
\includegraphics[width=.86\linewidth]{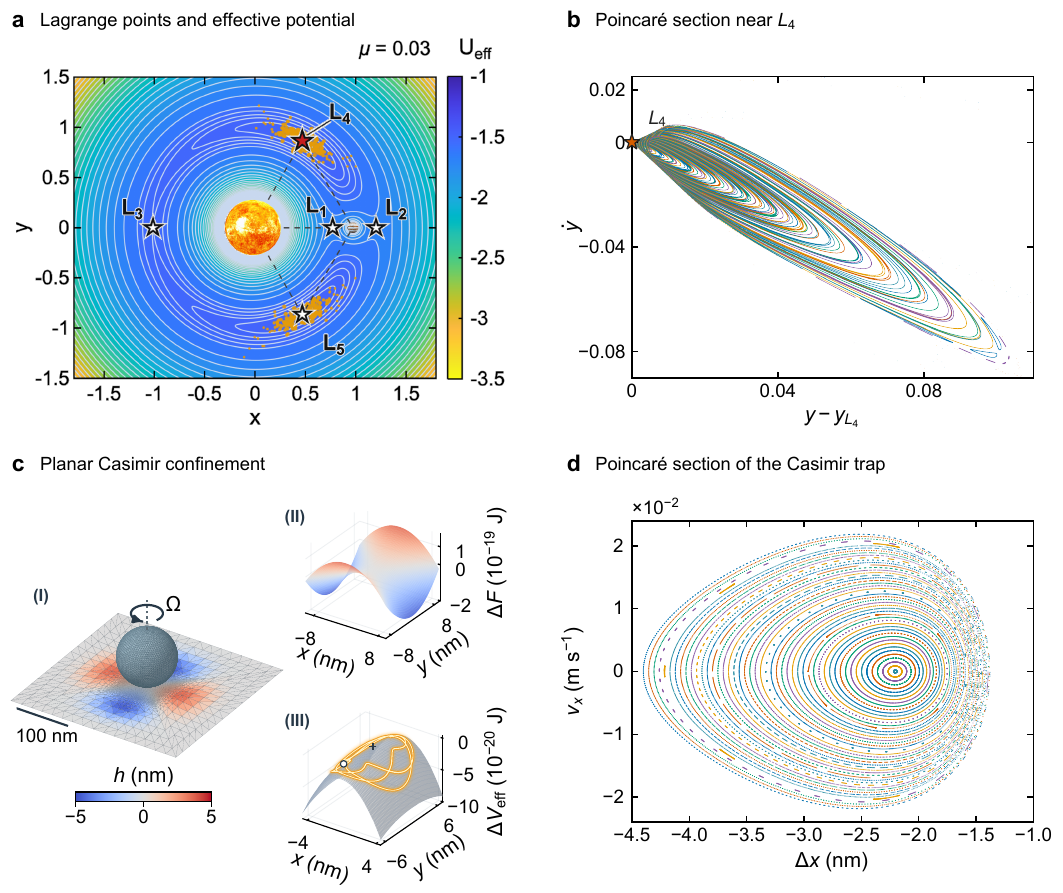}
\caption{\label{fig:planar}From $L_4$ to planar CL trapping.
(a) Planar effective potential in the rotating frame and (b) Poincar\'e section at $x=x_{L_4}$, $\dot x>0$, both for $\mu=0.03$.
Color indicates the initial distance from $L_4$. The orbits have different Jacobi constants.
(c) Perfectly conducting sphere and substrate (I), relative free energy at $300\,\mathrm{K}$ (II), and an orbit on the effective potential surface (III).
The sphere has radius $50\,\mathrm{nm}$ and mass $1.011\times10^{-17}\,\mathrm{kg}$. Its center lies $55\,\mathrm{nm}$ above the reference plane.
(d) Poincar\'e section at $y=0$, $v_y>0$, for trajectories of equal Jacobi energy.}
\end{figure}

\lead{From \texorpdfstring{$L_4$}{L4} to planar CL trapping}
Jupiter's leading Trojan asteroids librate about $L_4$, $60\degree$ ahead of the planet~\cite{r7}.
In the circular restricted three-body problem, $L_1$--$L_3$ are saddles of the planar effective potential, while $L_4$ and $L_5$ are maxima [Fig.~\ref{fig:planar}(a)].
The Coriolis force stabilizes in-plane motion at these maxima when the smaller primary's mass fraction $\mu$ satisfies $27\mu(1-\mu)<1$~\cite{r8}.
The nested curves in the Poincar\'e section [Fig.~\ref{fig:planar}(b)] reveal quasiperiodic motion near $L_4$.

\newpage
External driving lets us choose the rotation axis and frequency of the Casimir sources independently.
Let the axis be normal to the plane of motion and pass through an in-plane stationary point of the Casimir free energy $\FC(\rvec)$.
With this point as the origin, the quasistatic equation of motion in the rotating frame is~\mbox{\cite{r12,r13}}
\begin{equation}
\label{eq:motion}
\begin{aligned}
 m\ddot{\rvec}+2m\Omega\,\nvec\times\dot{\rvec}&=-\nabla\veff,\\
 \veff&=\FC-\tfrac12 K|P\rvec|^2 .
\end{aligned}
\end{equation}
Here $m$ is the probe mass, $\Omega=2\pi f$ is the angular speed, and $K=m\Omega^2$. The operator $P=I-\nvec\nvec^{\trans}$ projects onto the plane normal to the unit vector $\nvec$ along the rotation axis.
For in-plane principal curvatures $h_1\le h_2$ of $\FC$, linearizing Eq.~\eqref{eq:motion} gives
\begin{equation}
\label{eq:planar}
 \lambda^2-(h_1+h_2+2K)\lambda+(h_1-K)(h_2-K)=0 ,
\end{equation}
where $\lambda=m\omega^2$ for a mode of angular frequency $\omega$.
For $K>h_2$, the stationary point becomes a maximum of $\veff$.
Equation~\eqref{eq:planar} has two distinct positive roots for some such $K$ if and only if $h_1+3h_2>0$~\cite{r13}.

We apply this criterion to a sphere held at fixed height above a rotating saddle-shaped substrate [Fig.~\ref{fig:planar}(c)].
Away from the center, the gap and free energy decrease along $x$ and increase along $y$.
The surface multiple-scattering expansion (MSE)~\mbox{\cite{r14,r15,r16}} gives $(h_1,h_2)=(-3.649,3.139)\,\mathrm{mN/m}$ (Supplemental Material, Sec.~S1), so $-h_1/h_2=1.16<3$.
At $f=3.057\,\mathrm{MHz}$, Eq.~\eqref{eq:planar} predicts modes at 1.32 and $3.96\,\mathrm{MHz}$.
In nonlinear simulations, all 48 trajectories remain bounded for 1536 revolutions. Their Poincar\'e section [Fig.~\ref{fig:planar}(d)] reproduces the nested curves near $L_4$.
An external force must still balance the normal attraction.

\lead{Curvature limit for rotation about a principal axis}
Near $L_4$, gravity restores out-of-plane displacements, so planar stability implies three-dimensional stability.
In Fig.~\ref{fig:planar}(c), the Casimir force always pulls the probe down toward the substrate. The probe is stable in the plane but has no vertical equilibrium.

Vertical stability requires the vertical force to vanish at equilibrium and to oppose small vertical displacements.
Placing the attractive sources in the same horizontal plane as the probe meets both requirements.
Two identical point sources placed symmetrically about the probe also balance the in-plane forces.

At the midpoint the free energy has a maximum along the line of centers and a minimum along each transverse direction.
The Hessian \mbox{$H=\nabla\nabla\FC$} thus has principal curvatures $\kappa_1<0$ and $\kappa_2=\kappa_3>0$.
Rotation about the line of centers leaves the instability along it unchanged.
For rotation about either transverse principal axis, the axial mode is independently stable.
Substituting $(\kappa_1,\kappa_3)$ into Eq.~\eqref{eq:planar} gives the stability condition
\[
  \chi\equiv-\frac{\kappa_1}{\kappa_3}<3 .
\]
For a power-law potential $U(r)=-C/r^\nu$, we have $\chi=\nu+1$.
Newtonian gravity gives $\chi=2$. The logarithmic electrostatic potential used by Luo \emph{et al.} to guide charged particles~\cite{r10} has an in-plane curvature ratio of 1.
Both satisfy the condition. Dipolar dispersion forces give $\chi=7$ and 8 in the nonretarded and retarded limits, respectively~\cite{r11}, well above the bound.
Although the two restoring stiffnesses are equal, only one can counter the instability when the system rotates about a principal axis.

\begin{figure}[!tbp]
\centering
\includegraphics[width=.94\linewidth]{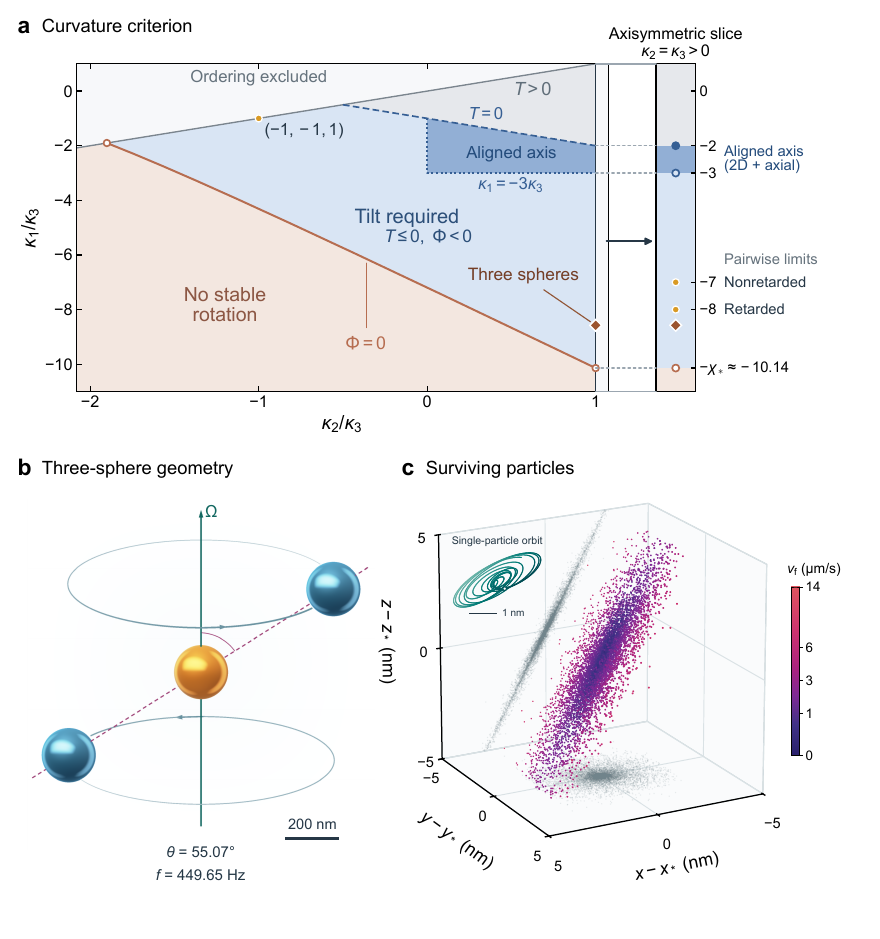}
\caption{\label{fig:three}Curvature spectra and three-dimensional trapping.
(a) For $T\le0$, rotation about a principal axis suffices in the dark blue region ($\kappa_2>0$ and $\kappa_1>-3\kappa_3$). The light blue region requires a tilted axis. No stabilizing rotation exists in the orange region. The strip at right shows the slice $\kappa_2=\kappa_3$.
(b) Two source spheres rotate about a tilted axis through their midpoint. All three radii are $100\,\mathrm{nm}$. Each source center is $600\,\mathrm{nm}$ from the probe center.
(c) Of the 8252 trajectories that remain confined over the observation time, 8133 end inside the plotted cube ($\pm5\,\mathrm{nm}$ along each axis). Color indicates final speed in the rotating frame. Gray dots are projections. The inset shows the first 24 revolutions of one trajectory.}
\end{figure}

\lead{Axis tilt and three-mode coupling}
Can both restoring directions act together?
For an arbitrary rotation axis $\nvec$ through a stationary point of $\FC$, decompose a small displacement as $\uvec=\xi\nvec+\uvec_\perp$.
Linearizing Eq.~\eqref{eq:motion} and projecting along the axis gives
\begin{equation}
 \label{eq:axial}
 m\ddot{\xi}=-p\xi-(PH\nvec)\cdot\uvec_\perp,
 \qquad p=\nvec^{\trans}H\nvec .
\end{equation}
Along a principal axis, $PH\nvec=0$ and the axial motion decouples.
Tilting the axis introduces a mixed curvature $g=|PH\nvec|$ that couples the axial and transverse motions.
The Coriolis force couples the two transverse directions.
Together, these couplings can stabilize all three modes even for negative axial curvature $p$.

At any stationary point, let $\kappa_1\le\kappa_2\le\kappa_3$ be the principal curvatures and $\evec_i$ the corresponding principal axes.
Define $T=\sum_i\kappa_i$ and $S=\sum_{i<j}\kappa_i\kappa_j$.
For the three modes, $\lambda=m\omega^2$ satisfies~\cite{r12}
\begin{equation}
 \label{eq:cubic}
 \begin{gathered}
 \lambda^3-a\lambda^2+b\lambda-c=0,\\
 \begin{aligned}
 a&=T+2K,\\
 b&=S-KT+K^2+3Kp,\\
 c&=\det H+Kp(K+p-T)+Kg^2 .
 \end{aligned}
 \end{gathered}
\end{equation}
Three distinct positive roots ensure linear stability.
Can the static curvatures alone tell us whether a stabilizing axis and rate exist?

The axis enters Eq.~\eqref{eq:cubic} only through $p$ and $g^2$.
For fixed $p$, the largest possible $g^2$ is $(p-\kappa_1)(\kappa_3-p)$, attained in the plane spanned by $\evec_1$ and $\evec_3$.
Eliminating the axis direction thus gives
\begin{equation}
 \label{eq:bound}
 \begin{aligned}
 3c&\le (K-\kappa_2)(b-b_0),\\
 b_0(K)&=S-KT+K^2+3\kappa_1\kappa_3 .
 \end{aligned}
\end{equation}
For $T\le0$, a positive sum of roots requires $K>-T/2$.
The monotonicity of $b_0(K)$ on this interval lets us eliminate the rotation rate as well~\cite{r13}.

\lead{Static criterion for three-dimensional stability}
At any stationary point of a potential with $T\le0$, a rotation axis and rate that yield three-dimensional linear stability exist if and only if
\begin{equation}
 \label{eq:criterion}
 \kappa_3>0,\qquad
 \Phi\equiv 3T^2+4S+12\kappa_1\kappa_3<0 .
\end{equation}
Here $\Phi=4b_0(-T/2)$.
Equation~\eqref{eq:criterion} depends only on the three static principal curvatures and applies irrespective of the form of the interaction.
Whenever it holds, one can choose a stabilizing axis in the $\evec_1$--$\evec_3$ plane.
Rotation can even stabilize two unstable directions, as for curvatures in the ratio $(-1,-1,1)$ [Fig.~\ref{fig:three}(a)].

Writing $\eta=\kappa_2/\kappa_3\le1$, we obtain from Eq.~\eqref{eq:criterion} the upper bound
\[
 \chi<\chi_+(\eta)
 =\frac{11+5\eta+4\sqrt{\eta^2+5\eta+7}}{3}.
\]
The function $\chi_+(\eta)$ increases strictly with $\eta$.
For an axisymmetric saddle ($\eta=1$), the interval in which stabilization requires a tilted axis is
\begin{equation}
 \label{eq:limit}
 3\le\chi<\chi_*=\frac{16+4\sqrt{13}}{3}\simeq10.1407 .
\end{equation}
Axisymmetric saddles thus set the global upper bound $\chi_*$ on the curvature ratio compatible with three-dimensional linear stability for $T\le0$.
Both dipolar limits, $\chi=7$ and 8, lie in this interval [gold dots in Fig.~\ref{fig:three}(a)].

The three spheres in Fig.~\ref{fig:three}(b) illustrate why all three modes matter.
At the operating point shown, the axial curvature is negative and the ratio of destabilizing to restoring stiffness in the transverse plane is 5.44, above the planar limit of 3.
Confining the probe either to the rotation axis or to the transverse plane gives unstable motion.
Releasing the constraint allows all three directions to couple and stabilizes the motion.

\begin{figure}[!tbp]
\centering
\includegraphics[width=1\linewidth]{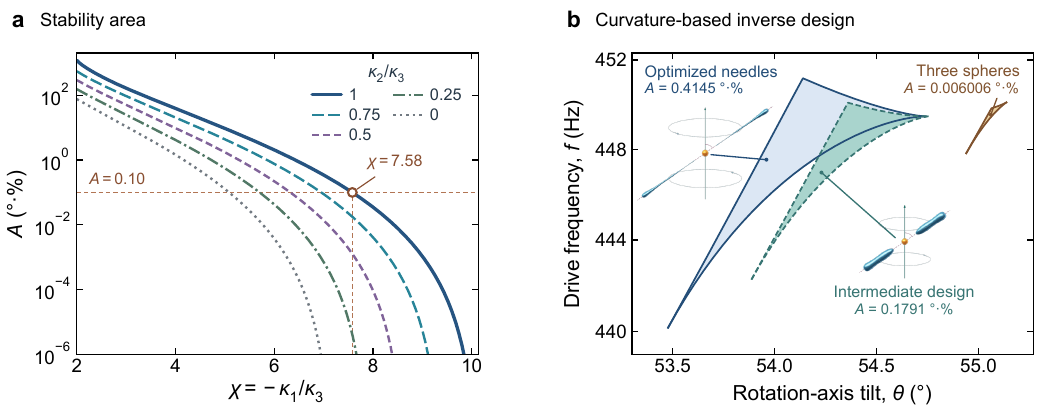}
\caption{\label{fig:design}Inverse design of the stability window through curvature.
(a) Area $A(\chi,\eta)$ for several values of $\eta=\kappa_2/\kappa_3$. The circle marks the target area on the axisymmetric curve.
(b) Stability windows for two spherical sources (ochre), rounded needles (dashed green), and independently optimized needles (solid blue).
The logarithmic frequency axis makes the plotted area proportional to $A$.
The two insets share the same axial scale. The transverse dimensions of the blue sources are magnified fourfold.}
\end{figure}

\lead{Testing the criterion with three spheres}
For the three perfectly conducting spheres in Fig.~\ref{fig:three}(b), electromagnetic multiple-scattering theory~\mbox{\cite{r14,r15}} gives the Casimir free energy at temperature $\Theta$ as
\begin{equation}
 \label{eq:energy}
 \FC=\kB\Theta\sum_{\ell=0}^{\infty}{}^{\prime}
 \ln\det\!\left[\mathcal{M}_\ell(\rvec)\mathcal{M}_{\ell,\infty}^{-1}\right].
\end{equation}
Here $\mathcal{M}_\ell$ couples the three spheres at imaginary frequency $2\pi i\ell\kB\Theta/\hbar$.
The subscript $\infty$ denotes infinite separation, and the prime assigns half weight to the zero-frequency term.

At $300\,\mathrm{K}$, the Hessian at the midpoint gives $\chi\simeq8.58$, slightly above the retarded point-dipole limit of 8.
Equation~\eqref{eq:limit} therefore requires a tilted axis [diamond in Fig.~\ref{fig:three}(a)].

We choose an angle $\theta=55.07\degree$ between the axis and the line of centers and a rotation frequency of $449.65\,\mathrm{Hz}$.
Despite the negative axial curvature, Eq.~\eqref{eq:cubic} has three distinct positive roots and all three modes are stable.
A laboratory-frame Floquet analysis independently confirms this result~\cite{r13}.

In nonlinear simulations~\cite{r13}, every sampled trajectory with a total initial modal amplitude of at most $6\,\mathrm{nm}$ remains confined for 200 revolutions [Fig.~\ref{fig:three}(c)].
The stability window around this operating point spans only $0.32\,\mathrm{Hz}$ at fixed tilt and $0.031\degree$ at fixed frequency.

\lead{Curvature-based inverse design with the MSE}
We optimize the source geometry to widen both intervals.
For~$\nvec=\evec_1\cos\theta+\evec_3\sin\theta$ with $0\le\theta\le90\degree$, define the area of the stability window as
\begin{equation}
 \label{eq:area}
 A=100\int\Delta\theta(f)\,\mathrm{d}\ln f .
\end{equation}
Here $\Delta\theta(f)$ is the total width in degrees of all tilt intervals for which Eq.~\eqref{eq:cubic} has three distinct positive roots at frequency $f$.
Since $\mathrm{d}\ln f=\mathrm{d}f/f$, we express $A$ in $\au$.

In units of $\kappa_3$, the curvature spectrum is $(-\chi,\eta,1)$, and $f$ enters Eq.~\eqref{eq:cubic} only through $K/\kappa_3=4\pi^2mf^2/\kappa_3$.
Scaling all curvatures by $\alpha>0$ shifts the window by $\tfrac12\ln\alpha$ along the $\ln f$ axis without changing its area.
Thus $A$ depends only on $\chi$ and $\eta$.

Figure~\ref{fig:design}(a) shows that $A$ grows rapidly as $\chi$ decreases at fixed $\eta$.
We can therefore infer the curvature ratio required for a target area.
For example, an axisymmetric design ($\eta=1$) requires $\chi\simeq7.58$ to reach $A=0.10\,\au$.

For each candidate shape, we extract the curvatures from three-body scattering calculations at several probe positions.
Our mixed-precision GPU/CPU implementation of the MSE~\cite{r16} sums all scattering orders within the discretized basis using Eq.~\eqref{eq:energy}, without the proximity force approximation.
On identical two-sphere meshes at eight Matsubara frequencies, it ran 38.2 times as fast as SCUFF-EM~\cite{r15} on 64 CPU cores~\cite{r13}.

Adapting an inverse design method for Casimir--Polder forces~\cite{r17}, we use a discrete adjoint to optimize the profiles of two needles related by inversion about the probe center.
At each step we adjust the gap to match $\kappa_3$ to the spherical benchmark and retain the new shape only if $A$ increases (Supplemental Material, Sec.~S4).

Both needle designs increase the ranges of stable tilt and frequency at fixed material, probe, and maximum transverse stiffness [Fig.~\ref{fig:design}(b)].
Rounded needles reduce $\chi$ to 7.32 and enlarge the area by a factor of 30 relative to the spherical sources.
An independent optimization of all shape parameters lowers $\chi$ to 6.91 and gives a 69-fold gain.

Any positive superposition of isotropic attractive potentials $-C_j/d_j^6$ obeys $\chi\ge6+\eta$~\cite{r13}.
For the optimized needles, $\eta\simeq1$, so this bound is close to 7.
The value $\chi\simeq6.91$ obtained from three-body scattering falls below this bound.
Our adjoint optimization varies only the source shape.
Changing the probe shape or the materials of the probe or sources would allow the same criterion to guide a search for other curvature combinations in the stable region of Fig.~\ref{fig:three}(a).

\begin{figure}[!tbp]
\centering
\includegraphics[width=.845\linewidth]{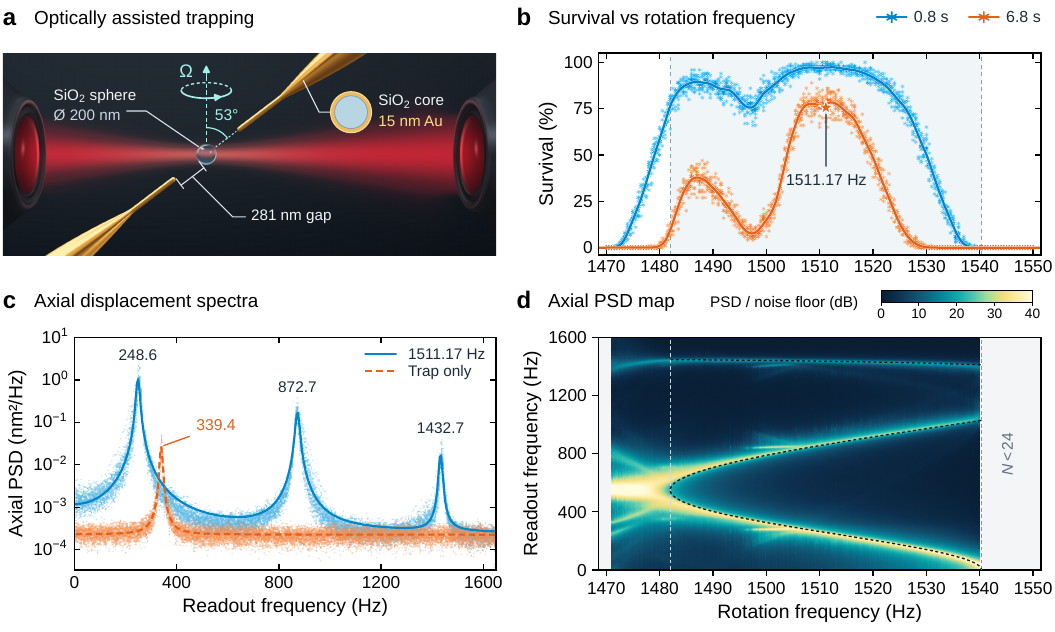}
\caption{\label{fig:optical}Simulations of optically assisted CL trapping.
(a) The gold coating is $15\,\mathrm{nm}$ thick, the gap on each side is $281\,\mathrm{nm}$, and $\kopt=4.2\times10^{-11}\,\mathrm{N/m}$.
(b) Survival probabilities at $0.8\,\mathrm{s}$ (blue) and $6.8\,\mathrm{s}$ (orange).
Light and dark asterisks show results for batches of 100 releases and for all 1000 releases at each frequency, respectively. Solid curves are binomial spline fits. The five-pointed star marks the operating point at $1511.17\,\mathrm{Hz}$.
(c) Axial displacement power spectra at this rotation frequency (blue) and in the optical trap alone (orange). Curves are fits and numbers give peak frequencies in hertz.
(d) Axial power spectral density in decibels relative to the detection noise floor. Black dashed curves show linear mode frequencies with feedback. Regions with fewer than 24 complete records are blank.
Vertical dashed lines in (b) and (d) mark the limits of undamped linear stability.}
\end{figure}

\lead{Optically assisted CL trapping and its spectral signatures}
Since Ashkin and Dziedzic demonstrated optical levitation of microspheres in high vacuum~\cite{r18}, experiments in levitated optomechanics have achieved feedback cooling of all three translational degrees of freedom of a nanoparticle~\cite{r19} and ground-state cooling of its center-of-mass motion~\cite{r20}.
We propose an experiment using these capabilities to test CL trapping.

\newpage
A fused-silica sphere of diameter $200\,\mathrm{nm}$ sits midway between two gold-coated silica needles [Fig.~\ref{fig:optical}(a)].
The rotation axis passes through the midpoint at $53\degree$ to the line joining the tips.
Along this line the Casimir force gradient is about 25 times the optical stiffness, so the optical trap cannot stabilize the sphere when the needles are stationary.
Including the optical stiffness in Eq.~\eqref{eq:cubic} gives a window of linear stability from 1482.00 to $1540.33\,\mathrm{Hz}$.

We sweep the rotation frequency at fixed optical stiffness and velocity feedback gain~\cite{r21}.
In each simulation the sphere starts from rest at the midpoint. We include collisions with nitrogen molecules, a fluctuating force, and camera readout noise~\cite{r13}.
With stationary needles, the median time to leave the simulation domain is only $1.05\,\mathrm{ms}$.
At the center of the window, $1511.17\,\mathrm{Hz}$, the fractions of trajectories that remain inside throughout the first 0.8 and $6.8\,\mathrm{s}$ are $97.3\%$ and $75.6\%$, respectively [Fig.~\ref{fig:optical}(b)].
At $1497\,\mathrm{Hz}$, also inside the window, only $8.3\%$ survive for $6.8\,\mathrm{s}$.
Linear stability alone does not guarantee long-term survival in the presence of noise.

With the needles removed, the optical trap also retains the sphere, but the axial displacement spectrum has a single peak at $339.4\,\mathrm{Hz}$.
With the needles rotating at $1511.17\,\mathrm{Hz}$, all three modes project onto the rotation axis, producing peaks at 248.6, 872.7, and $1432.7\,\mathrm{Hz}$ [Fig.~\ref{fig:optical}(c)].
As the rotation frequency increases, the first peak shifts down and the second shifts up, while the third moves little.
These shifts follow the three branches predicted by the linear model with feedback [Fig.~\ref{fig:optical}(d)].

After independently calibrating the isotropic optical stiffness $\kopt$ and subtracting the electrostatic background~\cite{r22}, one can also estimate the trace of the Casimir free-energy Hessian from the peak positions.
In the undamped linear limit, Eq.~\eqref{eq:cubic} gives
\begin{equation}
 \label{eq:trace}
 T=-\nabla\cdot\mathbf{F}_{\mathrm C}
 =m\left(\sum_{i=1}^{3}\omega_i^2-2\Omega^2\right)-3\kopt .
\end{equation}

\begingroup\setlength{\rightskip}{0pt plus 5em}
Converting the fitted peaks in Fig.~\ref{fig:optical}(c) to angular frequencies $\omega_i$ gives \mbox{$T\simeq-7.41\times10^{-10}\,\mathrm{N/m}$}. Static scattering gives \mbox{$-7.42\times10^{-10}\,\mathrm{N/m}$}.
At fixed optical stiffness, survival tests whether rotation stabilizes the sphere. The shifts of the three peaks probe the coupling between modes.
Such measurements could complement thermal Casimir tests of the low-frequency response of metals~\cite{r23}.

\endgroup
\lead{Conclusion}
We have shown that rotating sources can trap a nanoparticle near a saddle of the Casimir free energy even when axial motion and motion in the transverse plane are separately unstable.
Tilting the rotation axis couples all three modes and raises the upper bound on $\chi$ from 3 to 10.14, well above the dipolar values of 7 and~8.
At any stationary point with $T\le0$, our criterion determines from the static curvatures alone whether rotation can yield three-dimensional linear stability.
Optimizing the source geometry alone can increase the area of the stability window by nearly two orders of magnitude.
We propose a levitated optomechanics experiment to test Casimir--Lagrange trapping with a nanosphere between two rotating gold-coated needles.
This mechanism extends Lagrange stability from celestial to nanometer scales and opens a new route to three-dimensional levitation using vacuum fluctuations.

\end{document}